\documentclass[sigconf,nonacm]{acmart}
\usepackage{amsmath}
\usepackage{booktabs}
\usepackage{graphicx}

\title{Beyond Pooled AUC: Diagnosing Label Circularity, Background Dilution, and Low-FPR Calibration Collapse in LOTL Telemetry}

\author{Vignesh Kondeti}
\email{vigneshk1432@gmail.com}
\affiliation{\institution{Independent Security Research}\country{India}}

\author{Niruban R}
\email{nirubanravi.11@gmail.com}
\affiliation{\institution{Independent Security Research}\country{India}}

\author{Krishna Gupta}
\email{singlak999@outlook.com}
\affiliation{\institution{Independent Security Research}\country{India}}

\begin{document}
\sloppy

\begin{abstract}
Living-off-the-land (LOTL) attacks abuse native operating-system utilities such as \texttt{powershell.exe} and \texttt{bitsadmin.exe}, making them lexically similar to legitimate system administration. Consequently, detectors evaluated on public replay captures using randomized train/test splits and pooled ROC-AUC often appear highly accurate while failing under realistic deployment constraints. In this article, we present a systematic empirical audit across two complementary telemetry regimes: an 82,243-event Windows Sysmon/Security replay corpus (213 matched event pairs and 81,817 background events) and an independent DARPA OpTC host-attribution benchmark ($n=820$ deduplicated process-creation events across three attack campaigns).

Our experiments isolate four concrete evaluation failure modes. First, deterministic heuristic labeling reproduces all 213/213 positives with zero matches among negatives; a blinded two-annotator 100-event audit ($\kappa=0.634$ three-class; $\kappa=0.968$ binary-decided) contradicts legacy labels on 29 of 76 unanimous items, judging 60.0\% (24/40) of legacy positives benign and 13.9\% (5/36) of legacy negatives malicious. Second, matching split sizes and prevalence exactly across five random seeds still yields $0.989 \pm 0.004$ ROC-AUC versus $0.769$ under host-grouped evaluation, demonstrating that host and source leakage---not sample size---drives inflated scores. Third, pooled background events dilute lookalike errors: at a 1\% validation budget, TF-IDF flags 50.5\% (49/97) of paired hard negatives while flagging only 0.55\% of background events, and payload-only grouped recall collapses to zero because the validation threshold ($0.931$) exceeds the highest test score ($0.923$). Fourth, evaluating 1,404 community SigmaHQ rules via \texttt{pySigma} achieves a 0.036\% negative flag rate and 19.8\% legacy recall, excelling on obfuscated scripts (72.7\%--100\%) while missing process-lineage (2.0\%) and access-mask (13.3\%) attacks. On non-circular DARPA OpTC attribution, frozen \texttt{Qwen3-Embedding-0.6B} ($0.841$ macro-mean AUC) and TF-IDF ($0.816$) outperform \texttt{BGE-small} ($0.781$) and \texttt{SecBERT} ($0.652$), yet \texttt{SecBERT} drops to random chance ($0.500$) against same-host pre-attack controls. We distill these findings into a four-point evaluation checklist for practitioners and benchmark designers.
\end{abstract}


\maketitle

\section{Introduction}
Living-off-the-land (LOTL) tradecraft poses a distinct challenge for endpoint detection and response (EDR) and security information and event management (SIEM) pipelines. Because adversaries invoke native system binaries such as \texttt{powershell.exe}, \texttt{bitsadmin.exe}, \texttt{mshta.exe}, and \texttt{netsh.exe}, malicious commands frequently share tokens with routine administrative activity. In enterprise Security Operations Centers (SOCs), detectors must operate at very low false-positive rates ($\le 0.1\%$ FPR) to avoid overwhelming analysts with alert fatigue. Reporting high pooled ROC-AUC on public replay captures therefore obscures whether a model can actually separate malicious executions from benign lookalikes at operational thresholds.

Security machine-learning evaluations are also vulnerable to spatial/temporal leakage and distribution mismatch~\cite{arp2022,tesseract}. Yet public LOTL benchmarks built from replay repositories such as OTRF Security Datasets~\cite{otrf} and Splunk Attack Data~\cite{splunk} still commonly combine three fragile practices: (1) assigning positive labels via deterministic keyword or access-mask heuristics, (2) mining unmatched events from the same attack captures as ``benign'' negatives, and (3) evaluating models on randomized splits that mix events from the same hosts and capture sessions across training and testing.

In this article, we conduct a controlled, reproducible evaluation audit across two complementary telemetry regimes to measure how each of these practices distorts reported detector performance:
\begin{itemize}
  \item \textbf{Windows Sysmon/Security Replay Pilot (82,243 events):} We audit an 82,243-event replay corpus (213 matched positive/hard-negative pairs and 81,817 background events) across randomized, size-matched randomized, host-grouped raw JSON, and host-grouped payload-only configurations, comparing handwritten regexes, TF-IDF logistic regression, and 1,404 compiled community SigmaHQ rules~\cite{sigma}, alongside a two-annotator blinded 100-event human audit.
  \item \textbf{Independent DARPA OpTC Attribution Benchmark ($n=820$):} To eliminate circular rule labels entirely, we evaluate sparse TF-IDF and three frozen dense encoders (\texttt{BGE-small-en-v1.5}~\cite{bge}, \texttt{SecBERT}~\cite{secbert}, and \texttt{Qwen3-Embedding-0.6B}~\cite{qwen3}) across three cyclic campaign-disjoint folds of DARPA OpTC v1.0~\cite{optc}, paired with threshold-free same-host pre-attack and attack-day non-attributed control pools.
\end{itemize}

Specifically, we answer four research questions:
\begin{enumerate}
  \item \textbf{RQ1 (Label Circularity):} To what extent do deterministic replay-curation heuristics agree with independent, blinded human analysts?
  \item \textbf{RQ2 (Leakage vs.\ Sample Size):} How much of the performance gap between randomized and host-grouped splits persists when training, validation, and test sizes are matched exactly?
  \item \textbf{RQ3 (Dilution, Calibration, and Rules):} How do abundant background events conceal errors on paired lookalikes, why does low-FPR validation calibration collapse under domain shift, and where do 1,404 community SigmaHQ rules succeed or fail relative to sparse ML?
  \item \textbf{RQ4 (Non-Circular Attribution):} How well do sparse and frozen dense encoders generalize across unseen DARPA OpTC attack campaigns and same-host pre-attack controls?
\end{enumerate}

\section{Related Work}
\textbf{LOTL Detection.} Ongun et al.~\cite{lolal} introduced LOLAL, an active-learning framework for LOTL command detection combining analyst labeling with learned command representations. Trizna et al.~\cite{quasarnix} studied synthetic-data-driven detection of LOTL reverse shells under low-FPR operational constraints. Whereas those studies propose new detectors, our work audits the evaluation protocols and labeling assumptions underlying replay-derived LOTL benchmarks.

\textbf{Host-IDS and Provenance Evaluation.} Sequence-based log anomaly detectors such as DeepLog~\cite{deeplog} model execution-key transitions in system logs. Provenance-graph systems---including UNICORN~\cite{unicorn}, ProvDetector~\cite{provdetector}, NODLINK~\cite{nodlink}, MAGIC~\cite{magic}, and FLASH~\cite{flash}---capture multi-hop causal dependencies across processes, files, and sockets to detect stealthy multi-stage intrusions. However, many production SIEM/EDR pipelines and public replay benchmarks still score isolated telemetry events using rules, keyword heuristics, or text encoders. Our audit quantifies why isolated-event representations struggle specifically on process-lineage inversion and access-mask boundary cases.

\textbf{Methodological Pitfalls and Public Corpora.} Pendlebury et al.\ (TESSERACT~\cite{tesseract}) and Arp et al.~\cite{arp2022} formalized spatial/temporal leakage, base-rate fallacy, and spurious correlations in security ML. Gardner et al.~\cite{contrast} motivated contrast sets to probe local decision boundaries. We instantiate these principles for Windows and OpTC endpoint telemetry using OTRF~\cite{otrf}, Splunk Attack Data~\cite{splunk}, SigmaHQ~\cite{sigma}, and the Inria-corrected DARPA OpTC attribution release~\cite{optc}.

\section{Datasets and Two-Annotator Blinded Audit}
\subsection{Windows Replay Pilot (82,243 Events)}
The Windows replay pilot ingests 11 OTRF JSON-line captures and 5 Splunk Attack Data XML logs, canonicalizing host aliases and well-known security identifiers into 82,243 distinct canonical JSON events: 213 matched pairs (426 member events) labeled by an upstream pilot curation script (\texttt{curate\_lotl\_corpus.py}) via heuristic rule matches, and 81,817 unmatched background events drawn as the complement from those same attack-replay captures. Within each split, each rule-positive event is paired with a lexically similar unmatched event (Jaccard token overlap $\ge 0.20$; observed mean $0.660$) and tagged under one of four heuristic tradecraft axes: \texttt{lineage\_inversion} (anomalous parent-child process trees), \texttt{entropy\_obfuscation} (encoded or obfuscated payloads), \texttt{access\_mask\_boundary} (process-access rights on sensitive targets such as \texttt{lsass.exe}), and \texttt{benign\_admin\_twin} (dual-use administrative utilities).

Table~\ref{tab:data} summarizes the host-grouped partition. Training uses three \texttt{theshire.local} hosts (OTRF), validation uses two \texttt{pandalab.com}/\texttt{crimsonia.net} hosts (OTRF), and testing uses nine attack-range hosts (Splunk). Notice two structural imbalances: validation is heavily skewed toward \texttt{access\_mask\_boundary} (82 of 87 pairs), and replay source co-varies with host group. Crucially, reapplying the curation heuristic reproduces all 213/213 positive labels with zero matches among paired negatives and background events---confirming that legacy metrics measure rule agreement rather than independent maliciousness.

\begin{table}[tbp]
\centering\footnotesize
\setlength{\tabcolsep}{3pt}
\caption{Windows replay pilot manifest counts by host-grouped split.}\label{tab:data}
\resizebox{\columnwidth}{!}{%
\begin{tabular}{lrrrrrr}
\toprule
Split & Hosts & Pairs & Background & Lineage & Encoding & Access / Admin \\
\midrule
Train & 3 & 30 & 2,045 & 11 & 5 & 8 / 6 \\
Validation & 2 & 87 & 1,900 & 2 & 1 & 82 / 2 \\
Test & 9 & 96 & 77,872 & 49 & 11 & 30 / 6 \\
\bottomrule
\end{tabular}}
\end{table}

\subsection{Two-Annotator Blinded 100-Event Audit (RQ1)}
To measure legacy label noise without circularity, we constructed a shuffled, blinded 100-event audit sample (50 legacy positives and 50 legacy negatives) with all split, pair, and heuristic tags removed. Two of the authors (a security researcher and a security engineer) independently labeled all 100 events in separate reshuffled orders as \texttt{malicious}, \texttt{benign}, or \texttt{uncertain} using visible Sysmon and Security fields (including \texttt{EventID=10} \texttt{GrantedAccess} masks and process parent/child fields) according to a shared annotation rubric: separating query-only \texttt{0x1000}/\texttt{0x1400} accesses by OS/VM services from \texttt{0x1010}/\texttt{0x1410}/\texttt{0x1fffff} credential-reading accesses, flagging explicit attack tooling, and marking events with ambiguous parent/child context as \texttt{uncertain}.

Inter-annotator agreement was substantial across all three classes (\textbf{Cohen's $\kappa = 0.634$}, 80.0\% raw agreement; Annotator~2 conservatively marked 22 events \texttt{uncertain} versus 5 for Annotator~1) and near-perfect on the $n=77$ items where both raters assigned a binary verdict (\textbf{$\kappa = 0.968$}, 76/77 = 98.7\% agreement). Table~\ref{tab:audit} reports the unanimous human consensus against legacy labels. Among the 76 unanimous binary consensus items, \textbf{24 of 40 (60.0\%)} legacy positives were unanimously judged \texttt{benign}---predominantly \texttt{VBoxService.exe} and \texttt{svchost.exe} performing query-only \texttt{0x1000} or \texttt{0x1400} \texttt{EventID=10} accesses to \texttt{lsass.exe}, alongside routine browser DNS queries. Conversely, \textbf{5 of 36 (13.9\%)} legacy negatives were unanimously judged \texttt{malicious}, including Cobalt Strike \texttt{beacon\_jquery.exe}, \texttt{artifact\_trickbot\_ryuk.exe}, and \texttt{WINWORD.EXE} full-access (\texttt{0x1fffff}) events. Individually, Annotator~1 contradicted 38 of 95 decided legacy labels ($31/50 = 62.0\%$, 95\% Wilson CI [48.2\%, 74.1\%] positives benign; $7/50 = 14.0\%$, 95\% CI [7.0\%, 26.2\%] negatives malicious).

\begin{table}[tbp]
\centering\footnotesize
\setlength{\tabcolsep}{3pt}
\caption{Two-annotator blinded audit ($n=100$): unanimous binary consensus ($n=76$) vs.\ legacy heuristic labels.}\label{tab:audit}
\resizebox{\columnwidth}{!}{%
\begin{tabular}{lrrr}
\toprule
Legacy Heuristic Role & Unanimous Benign & Unanimous Malicious & Disagreement / Uncertain \\
\midrule
Legacy Positive ($n=50$) & 24 (48.0\%) & 16 (32.0\%) & 10 (20.0\%) \\
Legacy Negative ($n=50$) & 31 (62.0\%) & 5 (10.0\%) & 14 (28.0\%) \\
\bottomrule
\end{tabular}}
\end{table}

\subsection{Independent DARPA OpTC Attribution Benchmark}
To evaluate models on non-circular ground truth, we construct a separate benchmark from DARPA OpTC v1.0 and the Inria host-attribution archive (commit \texttt{644f41fb}, 360,567 attributed events)~\cite{optc}. Here, positive labels represent upstream PID/time-window and descendant-process attack attributions rather than keyword heuristics. We focus on \texttt{PROCESS/CREATE} as the primary unit (746 attributed events); \texttt{access\_mask\_boundary} is unsupported in the scanned eCAR schema. Pre-attack negatives were collected from 42 non-attributed hosts on September 16 (hours 19--23; 30.68M lines scanned, retaining 1,239 process creations by host/unit/hour hash-priority sampling).

After strict cross-partition payload deduplication and conflict removal (which removes 1,087 cross-partition duplicates and 76 within-partition duplicates), \texttt{PROCESS/CREATE} retains $n=820$ unique payloads across three campaign-disjoint partitions: Campaign~1 (523 positive, 48 negative), Campaign~2 (72 positive, 62 negative), and Campaign~3 (53 positive, 62 negative). These are evaluated in three cyclic leave-one-campaign-out folds (training on one campaign, validating on the second, and testing on the third). For the secondary \texttt{SHELL/COMMAND} unit, cross-partition deduplication removes 104,644 of 168,785 records, leaving Campaign~3 with zero unique positives and preventing three-fold evaluation.

\section{Evaluation Methodology}
\textbf{Sparse and Handwritten Rule Baselines.} \texttt{KeywordRegex} computes the fraction of three handwritten regular expressions matching an event. \texttt{TFIDF-LogReg} fits word unigrams and bigrams (maximum 4,096 features) on the training split with class-balanced logistic regression ($C=1.0$, seed 42). We evaluate \texttt{TFIDF-LogReg} on both full canonical JSON (\texttt{raw}) and schema-stripped payload values (\texttt{payload}), where JSON keys and host/user metadata fields are removed.

\textbf{Community SigmaHQ Baseline (\texttt{pySigma}).} Using \texttt{pySigma} v2.2.0, we compiled all 1,404 matching Windows rules from SigmaHQ~\cite{sigma} across four categories: \texttt{process\_creation} (1,193 rules), \texttt{ps\_script} (165), \texttt{process\_access} (23), and \texttt{dns\_query} (23), with zero skipped rules. We normalize Security EventID 4688 field names (\texttt{NewProcessName}, \texttt{ParentProcessName}, \texttt{ProcessCommandLine}) to Sysmon conventions and evaluate all 1,404 rules over all 78,064 grouped test events, reporting both the $\ge 1$-rule-match operating point and rank-based ROC-AUC by matched rule count.

\textbf{Matched-Size Random Ablation and Cluster-Bootstrap CIs.} The original randomized split (40\% train, 15\% validation, 45\% test for pairs; 32\%/7\%/61\% for background) trains on more examples than the grouped split (30 pairs and 2,045 background). To isolate host/source leakage from sample size, we run a five-seed \textbf{matched-size random ablation} (seeds 42--46) sampling exact 30/87/96 pair counts and 2,045/1,900/77,872 background counts. Because events on the same host share session structure, we compute 1,000-replicate \textbf{host-cluster bootstrap 95\% CIs} (resampling the 9 test hosts) and \textbf{pair-cluster 95\% CIs} (resampling the 96 test pairs).

\textbf{Low-FPR Threshold Calibration.} For target validation false-positive budget $\alpha \in \{0.01, 0.001\}$, let $n$ be the number of pooled validation negatives and $k = \lfloor \alpha n \rfloor$. Sorting validation negative scores in ascending order, the threshold $\tau$ is the $(n-k)$-th score, predicting positive iff $s > \tau$. When $k < 10$, the empirical tail is under-resolved and marked accordingly.

\textbf{OpTC Dense Probes and Control Pools.} On OpTC \texttt{PROCESS/CREATE}, we compare \texttt{TFIDF-LogReg} against frozen linear probes ($C=1.0$, class-balanced logistic regression) over three encoders truncated at 512 tokens (0/820 truncated): \texttt{BAAI/bge-small-en-v1.5}~\cite{bge} (CLS pooling), \texttt{jackaduma/SecBERT}~\cite{secbert} (masked mean pooling), and \texttt{Qwen/Qwen3-Embedding-0.6B}~\cite{qwen3} (last-token pooling). Because validation negatives per OpTC campaign ($n \in \{48, 62\}$) yield $k = 0 < 10$, 1\% operating points are withheld; instead, we evaluate threshold-free ROC-AUC separating attributed test positives from two test-only control pools: \texttt{same\_host\_preattack} ($n=350, 96, 56$) and \texttt{attack\_day\_not\_attributed} ($n=1,008$ per fold).

\begin{figure*}[tbp]
\centering
\includegraphics[width=0.92\textwidth]{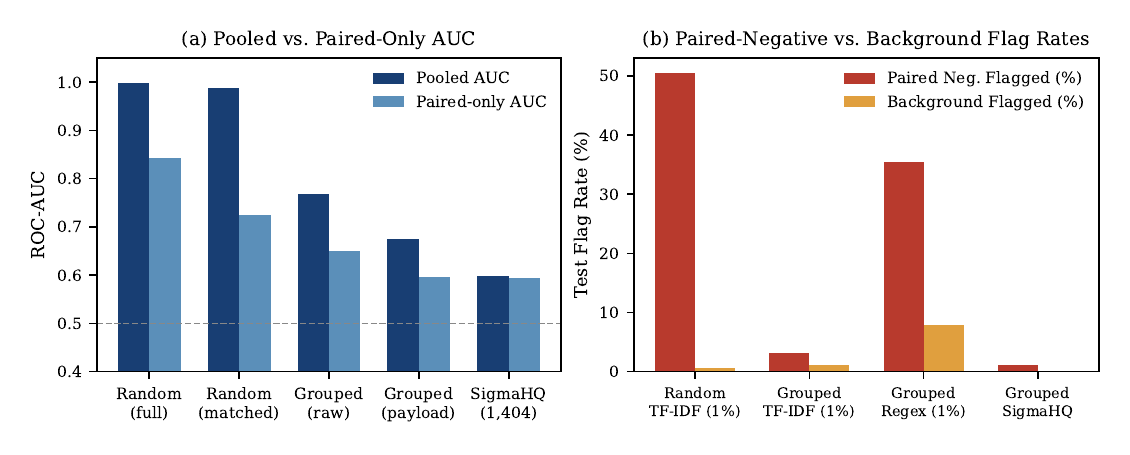}
\caption{(a) Pooled vs.\ paired-only ROC-AUC across random, matched-size random, host-grouped, and SigmaHQ evaluations. (b) Paired lookalike negative flag rates vs.\ background flag rates, exposing base-rate dilution.}\label{fig1}
\end{figure*}

\section{Experimental Results}
\subsection{RQ2: Host/Source Leakage vs.\ Sample Size}
Table~\ref{tab:auc} and Fig.~\ref{fig1}(a) compare ranking performance across splits and representations. On the full random split, \texttt{TFIDF-LogReg} reaches $0.998$ pooled AUC and $0.844$ paired-only AUC. Crucially, when split sizes and class prevalence are \textbf{matched exactly} to the grouped split across five seeds, \texttt{Random/raw (matched)} still achieves \textbf{$0.989 \pm 0.004$ pooled AUC} ($0.724 \pm 0.013$ paired AUC; $0.464 \pm 0.041$ AP).

Switching to \texttt{Grouped/raw} drops pooled AUC to $0.769$ (host-cluster 95\% CI [0.628, 0.988]), paired AUC to $0.650$ (pair CI [0.608, 0.696]), and AP to $0.204$. Stripping JSON keys and metadata (\texttt{Grouped/payload}) lowers pooled AUC further to $0.675$ (host-cluster CI [0.486, 0.986], crossing chance) and paired AUC to $0.595$. Although the 9-host bootstrap CI on pooled AUC is wide, the non-overlapping paired-only AUC ($0.724 \pm 0.013$ vs.\ $0.650$ [0.608, 0.696]) and AP ($0.464 \pm 0.041$ vs.\ $0.204$) confirm that host and source leakage---not training-set size---drives the random-split inflation.

\begin{table*}[tbp]
\centering\footnotesize
\setlength{\tabcolsep}{4pt}
\caption{Windows replay pilot: pooled ROC-AUC, average precision (AP), paired-only AUC, and 1,000-replicate cluster-bootstrap 95\% CIs (legacy rule labels).}\label{tab:auc}
\resizebox{\textwidth}{!}{%
\begin{tabular}{llrrrr}
\toprule
Configuration & Model & AUC [95\% Host CI] & AP [95\% Host CI] & Paired AUC [95\% Pair CI] & Wins/Ties/N \\
\midrule
Random/raw (40/15/45) & KeywordRegex & 0.544 & 0.002 & 0.516 & 3/94/97 \\
Random/raw (40/15/45) & TFIDF-LogReg & 0.998 & 0.562 & 0.844 & 87/1/97 \\
Random/raw (matched, 5 seeds) & TFIDF-LogReg & 0.989 $\pm$ 0.004 & 0.464 $\pm$ 0.041 & 0.724 $\pm$ 0.013 & --- \\
Grouped/raw & KeywordRegex & 0.710 & 0.005 & 0.573 & 14/82/96 \\
Grouped/raw & TFIDF-LogReg & 0.769 [0.628, 0.988] & 0.204 [0.099, 0.753] & 0.650 [0.608, 0.696] & 74/0/96 \\
Grouped/payload & TFIDF-LogReg & 0.675 [0.486, 0.986] & 0.090 [0.052, 0.438] & 0.595 [0.555, 0.643] & 67/0/96 \\
Grouped (all fields) & SigmaHQ (1,404 rules) & 0.599 & --- & 0.595 & 19/77/96 \\
\bottomrule
\end{tabular}}
\end{table*}

\subsection{RQ3: Background Dilution, Calibration Collapse, and SigmaHQ}
Table~\ref{tab:ops} and Fig.~\ref{fig1}(b) expose how pooled negative flag rates conceal lookalike errors. At the 1\% validation budget on \texttt{Random/raw} ($\tau=0.689$), TF-IDF flags 322 of 50,006 negatives (0.644\% overall)---appearing well within budget. Decomposing the negatives reveals that it flags \textbf{49 of 97 (50.5\%) paired lookalikes} while flagging only 273 of 49,909 (0.55\%) background events. Even at 0.1\%, it flags 3.1\% (3/97) of paired negatives versus 0.046\% of background.

\begin{figure*}[tbp]
\centering
\includegraphics[width=0.92\textwidth]{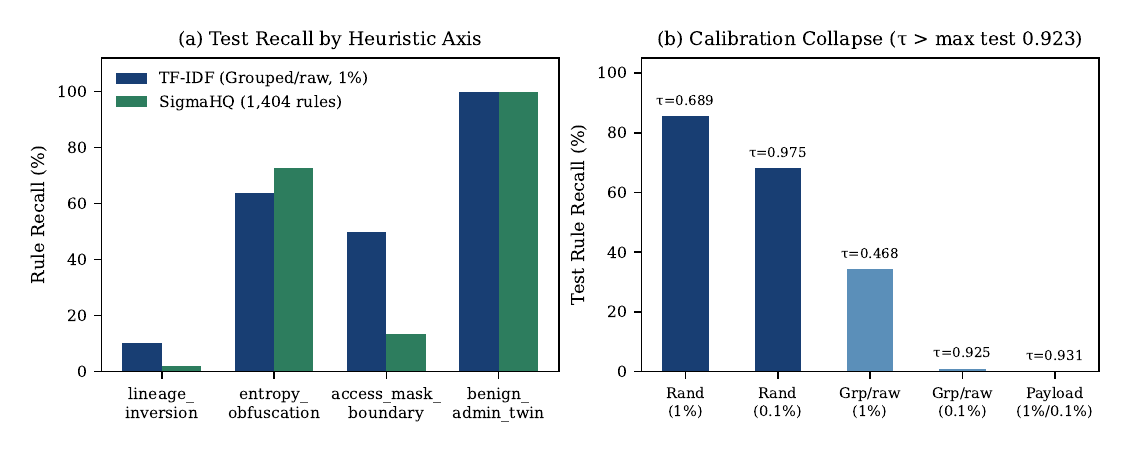}
\caption{(a) Per-axis test recall comparing TF-IDF (Grouped/raw @ 1\%) and 1,404 SigmaHQ rules. (b) Calibration collapse where validation thresholds overshoot test scores.}\label{fig2}
\end{figure*}

Under \texttt{Grouped/raw}, 1\% validation calibration ($\tau=0.468$) flags 33/96 positives (34.4\% recall) alongside 854 negatives (1.095\% test flag rate). At 0.1\% ($\tau=0.925$, $k=1$), recall drops to 1.0\% (1/96). Under \texttt{Grouped/payload}, recall collapses to \textbf{0.0\%} at both budgets (1\% and 0.1\%) despite 0.675 AUC---a pure calibration artifact (Fig.~\ref{fig2}b) caused by the validation threshold ($\tau=0.931$) exceeding the maximum test score ($0.923$).

\begin{table*}[tbp]
\centering\footnotesize
\setlength{\tabcolsep}{4pt}
\caption{Operating-point behavior on the Windows pilot ($\dagger$: $k < 10$ under-resolved validation budget; for \texttt{Grouped/payload}, 0.1\%$^\dagger$ yields the same $\tau=0.931$ and 0/96 recall). SigmaHQ evaluated at $\ge 1$ rule match.}\label{tab:ops}
\resizebox{\textwidth}{!}{%
\begin{tabular}{lllrrrrrr}
\toprule
Configuration & Model & Budget / Rule & $k$ & Threshold & Flagged Pos. & Neg. (Paired / BG) & Recall & Test Flag Rate \\
\midrule
Random/raw & TFIDF-LogReg & 1\% & 57 & 0.689 & 83/97 & 322 (49 / 273) & 85.6\% & 0.644\% \\
Random/raw & TFIDF-LogReg & 0.1\%$^\dagger$ & 5 & 0.975 & 66/97 & 26 (3 / 23) & 68.0\% & 0.052\% \\
Grouped/raw & KeywordRegex & 1\% & 19 & 0.000 & 48/96 & 6,202 (34 / 6,168) & 50.0\% & 7.955\% \\
Grouped/raw & TFIDF-LogReg & 1\% & 19 & 0.468 & 33/96 & 854 (3 / 851) & 34.4\% & 1.095\% \\
Grouped/raw & TFIDF-LogReg & 0.1\%$^\dagger$ & 1 & 0.925 & 1/96 & 0 (0 / 0) & 1.0\% & 0.000\% \\
Grouped/payload & TFIDF-LogReg & 1\% / 0.1\%$^\dagger$ & 19 / 1 & 0.931 & 0/96 & 0 (0 / 0) & 0.0\% & 0.000\% \\
Grouped (all fields) & SigmaHQ (1,404) & $\ge 1$ match & --- & $\ge 1$ & 19/96 & 28 (1 / 27) & 19.8\% & 0.036\% \\
\bottomrule
\end{tabular}}
\end{table*}

Evaluating 1,404 community SigmaHQ rules ($\ge 1$ match) flags 19/96 positives (19.8\% legacy recall) and only 28 of 77,968 negatives (\textbf{0.036\%} test flag rate: 1/96 paired negative and 27/77,872 background), reducing false alarms by $>220\times$ compared with \texttt{KeywordRegex} (7.955\%). Across the four heuristic axes (Fig.~\ref{fig2}a), SigmaHQ achieves 6/6 (100.0\%) on \texttt{benign\_admin\_twin} and 8/11 (72.7\%) on \texttt{entropy\_obfuscation}, but only 4/30 (13.3\%) on \texttt{access\_mask\_boundary} and 1/49 (2.0\%) on \texttt{lineage\_inversion} (where \texttt{Grouped/raw} TF-IDF also reaches only 5/49 = 10.2\%). Crucially, on the $n=24$ unanimous human-consensus items in the test split (16 malicious, 8 benign), SigmaHQ achieves 4/16 (25.0\%) recall with \textbf{0/8 (0.0\%) benign flags}, whereas \texttt{Grouped/raw} TF-IDF (at 1\%) gets 4/16 (25.0\%) recall with 2/8 (25.0\%) benign flags---demonstrating that SigmaHQ's lower legacy recall is partly explained by SigmaHQ refusing to flag benign events mislabeled by the legacy rule.

\subsection{RQ4: Non-Circular DARPA OpTC Attribution}
Table~\ref{tab:optc} reports the three-fold cyclic campaign-disjoint results on DARPA OpTC \texttt{PROCESS/CREATE} ($n=820$, zero truncation). Frozen \texttt{Qwen3-Embedding-0.6B} achieves the highest macro-mean AUC ($0.841$), followed by \texttt{TFIDF-LogReg} ($0.816$), \texttt{BGE-small} ($0.781$), and \texttt{SecBERT} ($0.652$). However, all four models exhibit substantial campaign-to-campaign variance, dropping to $0.578$--$0.621$ AUC on Campaign~2 versus $0.711$--$0.974$ on Campaign~3.

Evaluating against threshold-free control pools exposes representation fragility hidden by pooled AUC. Against \texttt{same\_host\_preattack} controls, \texttt{SecBERT} collapses to random chance ($0.500$ macro-mean AUC; $0.474$ against \texttt{attack\_day\_not\_attributed}), indicating that its $0.652$ main AUC largely reflects host or capture-day separation. \texttt{Qwen3-0.6B} ($0.757$ and $0.838$) and \texttt{TFIDF-LogReg} ($0.759$ and $0.720$) retain stronger control-pool separation, though even \texttt{Qwen3-0.6B} drops to $0.451$ on Campaign~2 \texttt{same\_host\_preattack}.

\begin{table}[tbp]
\centering\footnotesize
\setlength{\tabcolsep}{3pt}
\caption{DARPA OpTC \texttt{PROCESS/CREATE} ($n=820$): cyclic campaign-disjoint ROC-AUC and macro-mean ROC-AUC separating attributed positives from each test-only control pool (bold marks the highest score per summary column).}\label{tab:optc}
\resizebox{\columnwidth}{!}{%
\begin{tabular}{lrrrrrr}
\toprule
Model & Camp.\ 1 & Camp.\ 2 & Camp.\ 3 & Macro-Mean & Preattack Ctrl & Atk-Day Ctrl \\
\midrule
TFIDF-LogReg & 0.876 & 0.621 & 0.950 & 0.816 & \textbf{0.759} & 0.720 \\
BGE-small & 0.876 & 0.608 & 0.858 & 0.781 & 0.664 & 0.722 \\
SecBERT & 0.666 & 0.578 & 0.711 & 0.652 & 0.500 & 0.474 \\
Qwen3-0.6B & 0.938 & 0.612 & 0.974 & \textbf{0.841} & 0.757 & \textbf{0.838} \\
\bottomrule
\end{tabular}}
\end{table}

\section{Practitioner Evaluation Checklist}
To prevent inflated benchmark claims in operational SOC and academic evaluations, we distill four concrete controls from our audit:
\begin{enumerate}
  \item \textbf{Audit Label Independence and Access Masks:} Never evaluate detectors solely against heuristic-assigned labels. Audit a blinded stratified sample with at least two analysts (reporting Cohen's $\kappa$) and separate query-only \texttt{EventID=10} masks (\texttt{0x1000}/\texttt{0x1400}) from credential-reading rights.
  \item \textbf{Match Split Sizes Across Host-Disjoint Partitions:} When comparing randomized and host-grouped splits, match train/validation/test sizes and class prevalence exactly, report cluster-bootstrap confidence intervals, and include a schema-stripped (\texttt{payload}-only) ablation to separate payload signal from capture boilerplate.
  \item \textbf{Decompose Lookalike vs.\ Background Flag Rates:} Report paired hard-negative flag rates separately from abundant background flag rates so base-rate dilution cannot obscure lookalike failures, and benchmark against community SigmaHQ rules (\texttt{pySigma}) before claiming ML superiority.
  \item \textbf{Gate Low-FPR Calibration on $k \ge 10$:} Withhold $\alpha$-budget operating points whenever validation negatives yield $k = \lfloor \alpha n \rfloor < 10$, and pair validation-threshold results with threshold-free AUC against same-host pre-attack and attack-day non-attributed control pools.
\end{enumerate}

\section{Threats to Validity and Conclusion}
\textbf{Threats to Validity.} First, while our two-annotator blinded audit establishes strong agreement ($\kappa=0.634$ three-class; $\kappa=0.968$ binary) on 100 stratified events, the raters were two of the authors; independent external SOC-analyst adjudication and full-corpus labeling of all 426 pair members with full host process-tree context remain future work. Second, in the Windows pilot, OTRF versus Splunk formatting co-varies with host groups, and the validation split's 82/87 skew toward \texttt{access\_mask\_boundary} means the \texttt{Grouped/payload} calibration collapse ($\tau = 0.931 > 0.923$) reflects both cross-host shift and tactic/source mismatch; additionally, normalizing only \texttt{NewProcessName}, \texttt{ParentProcessName}, and \texttt{ProcessCommandLine} leaves Sysmon-only SigmaHQ fields (e.g., \texttt{OriginalFileName}, \texttt{Hashes}, \texttt{ParentCommandLine}) unpopulated on Security 4688 logs, which may contribute to low lineage recall. Third, in OpTC, pre-attack negatives come from a single evening window (Sept.\ 16, hours 19--23) across non-attributed hosts, Campaign~2 exhibits strong campaign-specific shift, and our dense comparison contrasts a 2021 MLM (\texttt{SecBERT}) under frozen mean-pooling against a 2025 contrastive embedding model (\texttt{Qwen3-Embedding-0.6B}) whose pretraining corpus may have seen public OpTC/LOTL artifacts. Finally, validation negatives ($n=1,987$ grouped pilot; $n \in \{48, 62\}$ OpTC) cannot resolve $\le 0.1\%$ FPR thresholds, motivating larger multi-day benign enterprise captures.

\textbf{Conclusion.} We demonstrated four concrete pitfalls that inflate apparent LOTL detection performance: (1) circular heuristic labels (60.0\%, 24/40 unanimous two-annotator legacy positives judged benign in blinded review), (2) host/source leakage persisting under size-matched random splits ($0.989 \to 0.769$), (3) background dilution masking 50.5\% paired-negative errors alongside threshold-calibration collapse, and (4) representation blind spots where 1,404 SigmaHQ rules excel on obfuscated scripts (72.7\%--100\%) at a 0.036\% negative flag rate yet miss \texttt{lineage\_inversion} (2.0\%) and \texttt{access\_mask\_boundary} (13.3\%). On independent DARPA OpTC attribution, \texttt{Qwen3-0.6B} ($0.841$) and \texttt{TFIDF-LogReg} ($0.816$) lead, while \texttt{SecBERT} falls to chance on same-host pre-attack controls---highlighting the need for lineage-aware, host-disjoint, low-FPR evaluation.

\textbf{Artifact Availability.} Audit scripts, \texttt{pySigma} harnesses, OpTC probes, and blinded 100-event manifests are available at \url{https://github.com/IamVigneshk/lotl-telemetry-eval-audit-2}.

\end{document}